\documentclass[aps,prd,groupedaddress,twocolumn]{revtex4}
\usepackage{booktabs}
\usepackage[parfill]{parskip}
\usepackage{graphicx}
\usepackage{amssymb}
\usepackage{epstopdf}
\usepackage{color}
\usepackage{float}
\usepackage{ulem}
\usepackage{graphicx}
\usepackage{pdfpages}
\usepackage{amsmath}
\usepackage[colorlinks=true,citecolor=blue,urlcolor=magenta,breaklinks]{hyperref}
\usepackage{xcolor}     
\newcommand{\NS}[1]{\textcolor{blue}{#1}}
\usepackage[justification=centering]{caption}

\usepackage{setspace}

\begin{document}

\title{Fractional Einstein Gravity and Inflationary Expansion}

\author{Francisco X. Linares Cede\~no}
\email{francisco.linares@umich.mx}
\affiliation{Facultad de Ciencias F\'isico-Matem\'aticas, Universidad Michoacana de San Nicol\'as de Hidalgo,
Edificio Alfa, Ciudad Universitaria, 58040 Morelia, Michoac\'an, M\'exico.}

\author{E. Contreras }
\email{ernesto.contreras@ua.es}
\affiliation{Departamento de F\'isica, Universidad de Alicante, Campus de San Vicente del Raspeig, E-03690 Alicante, Spain.\\}

\begin{abstract}
We investigate a fractional extension of gravitational dynamics and study how the nonlocal structure of the fractional derivative operator modifies vacuum-driven accelerated expansion in the early Universe, without invoking an inflaton field. The background evolves towards a de Sitter-like attractor with a constant fractional Hubble parameter, driven by a Mittag-Leffler scale factor, and the numerical evolution closely reproduces the growth rate of the Starobinsky model during the inflationary phase. However, the graceful exit required to end inflation is absent in the present formalism. The methodology's limitations and drawbacks are highlighted, and the role of the slow-roll parameters is discussed as an interpretive tool rather than as the mechanism determining the end of inflation. Possible extensions to cosmological perturbations—not yet developed in this model—are also outlined.
\end{abstract}

\maketitle
\section{Introduction}
Inflation was originally proposed as a mechanism to resolve the horizon, flatness and monopole problems of the standard Big Bang cosmology \cite{Guth1981,Linde1982,AlbrechtSteinhardt1982,Starobinsky1980}.
In its minimal realization, inflation corresponds to a phase of accelerated expansion,
\begin{equation}
\ddot a > 0 ,
\end{equation}
driven by an effective component with sufficiently negative pressure.
In conventional treatments this is modeled by a scalar field slowly rolling along a nearly flat potential.
Quantum fluctuations generated during this quasi–de Sitter stage provide the seeds of cosmic microwave background (CMB) anisotropies and large-scale structure \cite{Mukhanov1981,GuthPi1982,Bardeen1983}.

Beyond scalar-field realizations, it has long been recognized that accelerated expansion may arise from modifications of the gravitational sector itself. Higher-curvature corrections, such as the classic Starobinsky model~\cite{Starobinsky1980}, as well as more recent developments~\cite{Satoh:2008ck,Cano:2020oaa,Venikoudis:2021oee,Addazi:2025qra}, have been explored as mechanisms for early-time acceleration. In this class of models, curvature-squared terms, nonlocal operators such as $\Box^{-1}$~\cite{DeserWoodard2007,Woodard2014}, or infinite-derivative gravitational actions~\cite{Biswas2012} have been shown to generate inflationary or quasi--de Sitter solutions without introducing an explicit inflaton field.

In this broader perspective, accelerated expansion may be viewed as an effective manifestation of nonlocal gravitational dynamics, potentially originating from quantum corrections or ultraviolet completions of gravity.

Observations by the Planck satellite \cite{Planck2018,Planck2018Inflation} show that primordial scalar perturbations are nearly scale invariant, with spectral index $n_s \simeq 0.965$, small non-Gaussianity, and a suppressed tensor-to-scalar ratio. These results strongly favor single-field slow-roll scenarios with plateau-like potentials. Among them, Starobinsky inflation \cite{Starobinsky1980}, arising from the higher-curvature action
\begin{equation}
S = \frac{M_{\rm Pl}^2}{2} \int d^4x \, \sqrt{-g} \left( R + \frac{R^2}{6M^2} \right),
\label{staro_action}
\end{equation}
stands out for its predictive robustness. Here, $M$ is the mass scale that sets the magnitude of the quadratic curvature term. In the Einstein frame, this scenario is equivalent to a scalar-tensor theory with potential
\begin{equation}
V(\phi) = \frac{3}{4} M^2 M_{\rm Pl}^2 \left(1 - e^{-\sqrt{\frac{2}{3}}\,\phi / M_{\rm Pl}}\right)^2\, ,
\label{staro_V}
\end{equation}
leading to the well-known predictions
\begin{equation}
n_s \approx 1-\frac{2}{N}, \qquad r \approx \frac{12}{N^2},
\end{equation}
which lie in excellent agreement with the data for $N\sim 50$–$60$ e-folds.

Despite its phenomenological success, the inflationary paradigm remains theoretically open, particularly regarding its ultraviolet origin and the fundamental nature of the degrees of freedom driving the accelerated expansion.

The horizon problem, which is fundamentally a question about the origin of large-scale correlations in the early Universe, highlights the central role of causal structure in cosmology. While inflation explains these correlations through rapid accelerated expansion, it is natural to ask whether alternative mechanisms rooted in nonlocal gravitational dynamics could also contribute to establishing large-scale homogeneity. In this context, the horizon problem need not be attributed solely to insufficient expansion within a strictly local framework, but may instead point towards a more general underlying geometric structure. This motivates the exploration of generalized dynamical frameworks in which nonlocality is not introduced phenomenologically via explicit nonlocal operators, but rather emerges intrinsically from the differential structure itself. Fractional derivatives provide a concrete realization of temporal nonlocality, since their definition involves integral kernels that encode memory effects over the past history of the system.

In a recent work~\cite{Rasouli:2026hfy}, a fractional effective potential describing the transition from a nonsingular pre-inflationary phase to a quasi-de Sitter inflationary regime is introduced within a Newtonian cosmological framework. However, since inflation operates at energy scales close to the Planck scale and involves horizon-sized perturbations, a relativistic analysis is mandatory to properly address the background evolution and the generation of primordial fluctuations. Some contributions in this direction are~\cite{Socorro:2023ztq,Socorro:2023xmx,Socorro:2024mwn}, where the authors explore not only fractional but also non-commutative effects in K-essence quantum cosmology, studying both the isotropic Friedmann-Lemaître-Robertson-Walker (FLRW) and the anisotropic Bianchi I models.

More closely related to observational constraints on fractional cosmological models is the work~\cite{Barrientos:2020kfp}, where Type Ia supernova data are used to show that a fractional extension of the Friedmann equations can describe the accelerated expansion of the Universe without invoking dark energy. Remarkably, this same framework exhibits MOND-like behavior, which could also help address the dark matter problem. In subsequent works~\cite{Garcia-Aspeitia:2022uxz,Gonzalez:2023who}, the authors consider a fractional extension of cosmology based on Caputo derivatives, and constrain the fractional order using cosmic chronometers and Type Ia supernova data. Their findings support late-time cosmic acceleration without dark energy, consistent with the stability analysis performed for both flat FLRW and Bianchi I models. Even the so-called $H_0$ tension can be addressed within the framework of fractional cosmology~\cite{LeonTorres:2023ehd}. For a review discussing the use of fractional calculus in cosmology, focusing on modified Friedmann equations and dynamical-systems analyses, see~\cite{Micolta-Riascos:2023mqo}. Nevertheless, despite recent progress in placing observational constraints on fractional cosmological models, its implications for the primordial Universe have received little attention.

In this work, we investigate a fractional extension of the gravitational dynamics and show that, under the effective vacuum condition $p=-\rho$, the fractional field equations admit an accelerated phase governed by Mittag--Leffler growth, which generalizes the exponential expansion of de Sitter space through the nonlocal memory of the fractional operator. In contrast to previous approaches, which typically postulate a
fractional modification of the Friedmann equations or even introduce
ad hoc a functional form for the scale factor, we start from the
full Einstein field equations expressed in terms of the Caputo
derivative for a FLRW line element. This allows us to derive the
corresponding fractional Friedmann equations and to obtain an exact solution for the scale factor. The resulting solution is expressed in terms of the Mittag--Leffler function, which interpolates between a slowly-growing initial phase and an asymptotic de Sitter--like regime. For a modern review of the theory and applications of this function, see~\cite{gorenflo2020mittag}. This constructive approach provides a clear geometric interpretation of the fractional dynamics and allows us to identify the role played by the fractional order in shaping the expansion history.

The paper is organized as follows. In Sec.~\ref{frac_frame}, we introduce the Caputo derivative and the Mittag--Leffler function, which is an eigenfunction of the Caputo operator. Then, the fractional gravitational dynamics and the background equations are presented in Sec.~\ref{frac_einstein}. In Sec.~\ref{num_sec}, we obtain numerical solutions for both Starobinsky inflation and fractional inflation, and we show that for a specific value of the fractional parameter \(\eta\), the model mimics the inflationary scenario of the Starobinsky model. The physical interpretation of the model and its connection with the cosmological constant are discussed in Sec.~\ref{phy_interp}. Finally, in Sec.~\ref{final}, we summarize our main results and discuss the treatment of \textit{slow-roll-like} parameters as well as cosmological perturbations within the Mukhanov--Sasaki framework, and future research directions.

\section{Fractional Framework}\label{frac_frame}

We adopt a fractional geometric formulation based on Riemann--Liouville fractional integrals and Caputo derivatives \cite{KST2006,SKM1993}.
The fractional integral of order $\eta>0$ for some function $h(t)$ is defined as
\begin{equation}
(I_{a^+}^{\eta}h)(x)
=
\frac{1}{\Gamma(\eta)}
\int_a^x
\frac{h(t)}{(x-t)^{1-\eta}}dt .
\end{equation}

The fractional integral does not simply accumulate past values of $h(t)$.
Instead, it weights them with a memory kernel of the form
\begin{equation}
    (x-t)^{\eta-1}\, ,\quad {\rm{with}}\quad 0<\eta<1\, .
\end{equation}

For dynamical applications it is convenient to employ the \textit{Caputo derivative} $^{C}D_{a^+}^{\eta}$, which is defined as
\begin{equation}
^{C}D_{a^+}^{\eta} f = I_{a^+}^{m-\eta}\left(\frac{d}{dx}\right)^m f,
\qquad m=\lceil\eta\rceil\, ,
\label{caputo}
\end{equation}
which annihilates constants and is therefore well suited for physical boundary conditions. In the above, $m=\lceil\eta\rceil$ is the smallest integer greater than or equal to $\eta$; in particular, $m=1$ for $0<\eta<1$.

A central role is played by the Mittag–Leffler function
\begin{equation}
    E_{\eta}(z) = \sum_{k=0}^{\infty}\frac{z^k}{\Gamma(\eta k+1)}\, ,
    \label{mi-le}
\end{equation}
which satisfies
\begin{equation}
^{C}D_{t_0^+}^{\eta}
E_{\eta}\!\left[\lambda (t-t_0)^{\eta}\right]
=
\lambda
E_{\eta}\!\left[\lambda (t-t_0)^{\eta}\right]\, ,
\label{eigen}
\end{equation}
for $z = \lambda(t-t_0)^{\eta}$. Thus, the Mittag--Leffler function is an eigenfunction of the Caputo operator with lower terminal $t_0$, and then it generalizes the exponential law, $d(e^{\lambda t})/dt=\lambda e^{\lambda t}$, to fractional order dynamics.

\section{Fractional Einstein Equations and the inflationary dynamics}\label{frac_einstein}

Following Ref.~\cite{Contreras:2025enp}, we construct fractional geometric quantities by promoting ordinary derivatives to fractional Caputo operators (see Eq.~\eqref{caputo}).
Explicitly, we define
\begin{equation}
d_\mu^{\eta} \equiv \left(^{C}D_{0^+}^{\eta}\right)_{\mu},
\end{equation}
where, for convenience, we introduce the shorthand notation $d_\mu^{\eta}$ for the fractional derivative operator.

The Caputo operator in Eq.~\eqref{caputo} acts on functions of a single variable. In a four-dimensional spacetime, we associate one Caputo derivative to each coordinate,
\begin{equation}
  d^{\eta}_{\mu} \equiv {}^{C}D^{\eta}_{0^+,\,x^{\mu}},
  \qquad \mu = 0,1,2,3,
  \label{caputo4d}
\end{equation}
where ${}^{C}D^{\eta}_{0^+,\,x^{\mu}}$ denotes the Caputo derivative of order $\eta$ with respect to coordinate $x^{\mu}$~\cite{Contreras:2025enp}. The fractional Christoffel symbols and curvature tensors are then built by replacing every ordinary partial derivative $\partial_{\mu}$ with the corresponding fractional operator $d^{\eta}_{\mu}$, following the prescription of Ref.~\cite{Contreras:2025enp}.

Due to homogeneity and isotropy, a crucial simplification arises for the Friedmann–Lemaître–Robertson–Walker (FLRW) metric in Cartesian spatial coordinates, where all metric components depend only on the cosmic time coordinate $t$. Since the Caputo derivative of a constant vanishes identically~\cite{KST2006},
\begin{equation}
  {}^{C}D^{\eta}_{0^+}[c] = 0,\quad c\in\mathbb{R},
\end{equation}
the spatial fractional derivatives of every metric component vanish: $d^{\eta}_{i}\,g_{\mu\nu}=0$ for $i=1,2,3$. As a result, only the temporal operator $d^{\eta} \equiv d^{\eta}_{0}$ is dynamically relevant. This is the key simplification that makes the FLRW case tractable with standard Caputo operators, in contrast to the spherically symmetric case in $3+1$ dimensions, where trigonometric functions in the angular components introduce convergence issues under the Caputo operator (see the detailed discussion in Ref.~\cite{Contreras:2025enp}).

Using the FLRW metric for a spatially flat, homogeneous, and isotropic universe,
\begin{equation}
ds^2=-dt^2+A(t)\left(dx^2+dy^2+dz^2\right), \quad A(t)=a(t)^2\, ,
\label{flrw}
\end{equation}
the only non-vanishing fractional Christoffel symbols are
\begin{equation}
    \Gamma^{0}_{ij} = \tfrac{1}{2}\,d^{\eta}\!A\;\delta_{ij}\, ,\qquad \Gamma^{i}_{0j} = \frac{d^{\eta}\!A}{2A}\,\delta^{i}_{j}\, ,
    \label{christ}
\end{equation}
which are the direct fractional analogues of the standard FLRW connection coefficients, with $\dot{A}$ replaced by $d^{\eta}\!A$.

In general, the fractional Christoffel symbols are defined by direct analogy with the standard Levi--Civita connection, replacing ordinary derivatives with fractional operators~\cite{Calcagni:2011kn,Calcagni:2016azd},
\begin{equation}
\Gamma^\mu_{\nu\lambda} = \frac{1}{2} g^{\mu\delta}\left(d_\nu^{\eta}g_{\delta\lambda} + d_\lambda^{\eta}g_{\delta\nu} - d_\delta^{\eta} g_{\nu\lambda}\right).
\end{equation}

The corresponding curvature tensors are then constructed following the usual geometric prescription. In this framework, the fractional Einstein equations take the form
\begin{equation}
R_{\mu\nu} - \frac{1}{2} g_{\mu\nu} R = \kappa^2 T_{\mu\nu}\, ,\qquad \tilde{\nabla}_\mu T^\mu_{\ \nu}=0\, ,
\end{equation}
where $\tilde{\nabla}_\mu$ denotes the covariant derivative associated with the fractional connection~\cite{Calcagni:2011kn,Calcagni:2016azd}, and $\kappa^2=8\pi G$. In Eqs.~\eqref{rho_frac}--\eqref{p_frac} below we set $G=1$; physical units are restored in Sec.~\ref{phy_interp}.

A fundamental property of the Caputo operator is that it is defined with respect to a fixed lower limit of integration ($t_{0}=0$), which breaks general coordinate invariance: unlike the standard covariant derivative, $d^{\eta}_{\mu}$ does not transform as a tensor under arbitrary diffeomorphisms, so the theory does not respect full general covariance. This is an inherent feature of fractional gravity approaches~\cite{Contreras:2025enp,KST2006,SKM1993}.

In the present context, the preferred frame is naturally identified with the comoving frame of the FLRW Universe, and the symmetry breaking is controlled by the fractional order $\eta$: in the limit $\eta\to 1$, all fractional corrections vanish and standard General Relativity (GR)—with full diffeomorphism invariance—is recovered. The framework should therefore be understood as an effective description valid in the comoving frame, in the same spirit as other effective modified-gravity approaches that introduce a preferred foliation at the background level, rather than as a fundamental replacement of general relativity. Extending the formalism to a fully covariant fractional gravity theory remains an open problem beyond the scope of this work.

Given the line element~\eqref{flrw}, and the perfect-fluid energy-momentum tensor $T^{\mu}_{\;\nu}=\mathrm{diag}(-\rho,p,p,p)$, the fractional field equations reduce to~\cite{Contreras:2025enp}
\begin{align}
\rho &= -\frac{3}{32\pi}d^\eta\!\left(A^{-1}d^\eta A\right) + \frac{3}{32\pi A}d^\eta(d^\eta A)\, ,\label{rho_frac} \\
p &= -\frac{(d^\eta A)^2}{16\pi A^2} - \frac{3}{32\pi}d^\eta\!\left(A^{-1}d^\eta A\right) - \frac{1}{32\pi A}d^\eta(d^\eta A)\, .\label{p_frac}
\end{align}

\noindent It is worth noting that, unlike standard GR where the conservation law follows automatically from the contracted Bianchi identity, in the fractional setting it arises as an explicit compatibility condition that must be imposed alongside the field equations. Thus, the conservation law is obtained by requiring $\tilde{\nabla}_{\mu}T^{\mu}_{\ \ \nu}=0$ for $\nu=0$. Using the non-vanishing fractional Christoffel symbols~\eqref{christ},
\begin{eqnarray}
    0 &=& d^{\eta}T^{0}_{\;0}+\Gamma^{\mu}_{\mu\lambda}T^{\lambda}_{\;0}-\Gamma^{\lambda}_{\mu 0}T^{\mu}_{\;\lambda}\nonumber \\
    &=& d^{\eta}(-\rho)+\Gamma^{i}_{i0}T^{0}_{\;0}-\Gamma^{i}_{j0}T^{j}_{\;i}\nonumber \\
    &=& -d^{\eta}(\rho)-\dfrac{3\,d^{\eta}\!A}{2A}\,\rho-\dfrac{3\,d^{\eta}\!A}{2A}\,p\, ,\nonumber
\end{eqnarray}
with summation over $i,j=1,2,3$, which yields the fractional conservation equation
\begin{equation}
d^\eta \rho + \frac{3}{2}\frac{d^\eta A}{A}(\rho+p) = 0 \, .
\label{cons_eq}
\end{equation}

In the limit $\eta\to 1$ this reduces to the familiar result $\dot{\rho}+3H(\rho+p)=0$. This is consistent with the approach adopted in Ref.~\cite{Contreras:2025enp} for the $(2+1)$-dimensional case.

To investigate how the fractional geometric structure modifies vacuum-driven expansion, we consider the effective vacuum condition $p=-\rho$. In standard General Relativity, the acceleration equation reads
\begin{equation}
\frac{\ddot a}{a}
=
-\frac{4\pi}{3}\left(\rho+3p\right).
\end{equation}
Accelerated expansion therefore requires
\begin{equation}
\rho+3p<0,
\end{equation}
and the simplest realization of this condition is $p=-\rho$, corresponding to a de Sitter–like vacuum equation of state.

Here, this choice is not meant to introduce an external scalar inflaton sector.
Rather, it places the system in the dynamical regime that, in standard cosmology, leads to inflation, thereby allowing us to test whether the fractional field equations admit a consistent accelerated solution in this regime. Thus, considering the de Sitter--like equation of state $p=-\rho$, and combining Eqs.~\eqref{rho_frac}--\eqref{p_frac} leads to the following dynamical condition for the scale factor:
\begin{equation}
- 3\, d^\eta\!\left(A^{-1} d^\eta A\right)
- A^{-2}\left(d^\eta A\right)^2
+ A^{-1}d^\eta\!\left(d^\eta A\right)
= 0\, .
\label{p_minus_rho}
\end{equation}

This equation represents the fractional analogue of the vacuum consistency condition in standard cosmology.
To clarify its physical content, consider the limit $\eta\rightarrow 1$, where the fractional operator reduces to the ordinary derivative. In this case, the above expression simplifies exactly to
\begin{equation}
\frac{\ddot A}{A} - \left(\frac{\dot A}{A}\right)^2 = \frac{d}{dt}\left(\frac{\dot{A}}{A}\right) = 0,
\end{equation}
which immediately implies
\begin{equation}
\frac{\dot A}{A}=2\frac{\dot a}{a}=2H = {\rm const.}
\quad \Longrightarrow \quad
a(t) = a_0 e^{Ht},
\end{equation}
where, in this limit that recovers GR, $H=\dot{a}/a$ is the Hubble parameter. Thus, in the local limit, the condition $p=-\rho$ reproduces the standard de Sitter solution characterized by exponential expansion.

In the fractional case, Eq.~\eqref{p_minus_rho} can be interpreted as a nonlocal generalization of the de Sitter vacuum condition. The structure of the fractional derivatives encodes memory effects, which modify the expansion associated with the vacuum equation of state. In this sense, the fractional framework provides a nonlocal extension of the usual vacuum inflationary regime, without introducing an external inflaton sector.

Finally, one can verify explicitly that the fractional exponential solution
\begin{equation}
A(t) = E_\eta\left(\lambda t^\eta\right)\, ,
\label{mittag_leffler_sol}
\end{equation}
where $E_\eta$ denotes the Mittag–Leffler function, satisfies Eq.~\eqref{p_minus_rho}. This confirms that, under the condition $p=-\rho$, the fractional field equations admit a self-consistent de Sitter--like phase.

\section{Numerical solutions: comparison against standard scenarios}\label{num_sec}

In order to compare our fractional inflationary solution with standard scenarios such as the Starobinsky and de Sitter models, we numerically solve the coupled Einstein--Klein--Gordon system in standard General Relativity for the inflaton field with the Starobinsky potential given in Eq.~\eqref{staro_V}. In terms of the dimensionless variables defined below, the background evolution is governed by the Friedmann and Klein--Gordon equations,
\begin{eqnarray}
\tilde{H}^2 &=& \frac{1}{3}\left[\frac{1}{2}\dot{\tilde{\phi}}^2 + \tilde{V}(\tilde{\phi})\right], \qquad
\tilde{H} \equiv \frac{1}{a}\frac{da}{d\tilde{t}}, \\
\ddot{\tilde{\phi}} &=& -3\tilde{H}\dot{\tilde{\phi}} - \frac{d\tilde{V}(\tilde{\phi})}{d\tilde{\phi}},
\end{eqnarray}
where overdots denote derivatives with respect to the dimensionless cosmic time $\tilde{t}$. The dimensionless variables are introduced as
\[
\tilde{t} \equiv M_{\rm Pl}\, t,\qquad
\tilde{\phi} \equiv \frac{\phi}{M_{\rm Pl}},\qquad
\tilde{V}(\tilde{\phi}) \equiv \frac{V(\phi)}{M_{\rm Pl}^4}.
\]
For the Starobinsky mass scale, we adopt $M \simeq 1.3\times 10^{-5} M_{\rm Pl}$, which is consistent with the constraints derived from the amplitude of the primordial scalar power spectrum~\cite{Mukhanov1981,Starobinsky:1983zz,Kofman:1987ec,Linde:2025pvj}. The numerical range for the dimensionless time is $10^{-4}\leq \tilde{t}\leq 5\times 10^7$.

\begin{figure}[h!]
    \centering
    \includegraphics[width=8cm]{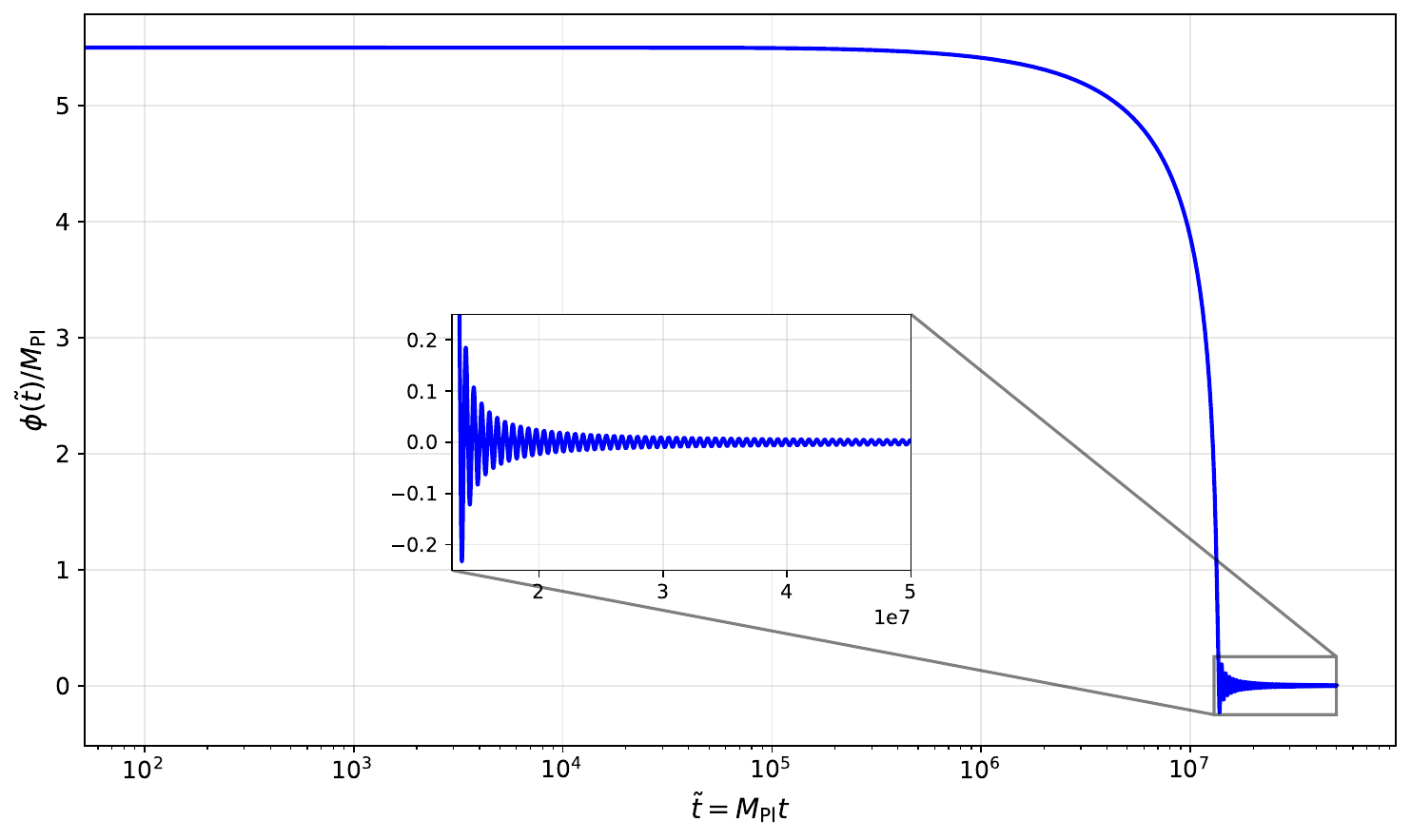}
    \caption{Evolution of the inflaton field as a function of dimensionless cosmic time $\tilde{t}$. The field is initially frozen at $\tilde{\phi}_0 = 5.5$ during the slow-roll phase, and then rolls down to the minimum of the potential, oscillating around it after inflation ends (see inset).}
    \label{num_sol_phi}
\end{figure}

The system is evolved from the initial conditions
\[
\tilde{\phi}_0 = 5.5,\qquad \dot{\tilde{\phi}}_0 = 0,\qquad a_0 = 1.
\]
The resulting dynamics of the inflaton field is displayed in Figure~\ref{num_sol_phi}. As can be seen, the field remains nearly frozen at its initial value during the slow-roll phase, before eventually rolling down the potential and entering a phase of damped oscillations around the minimum, as highlighted in the inset of the figure.

\begin{figure}[h!]
    \centering
    \includegraphics[width=8cm]{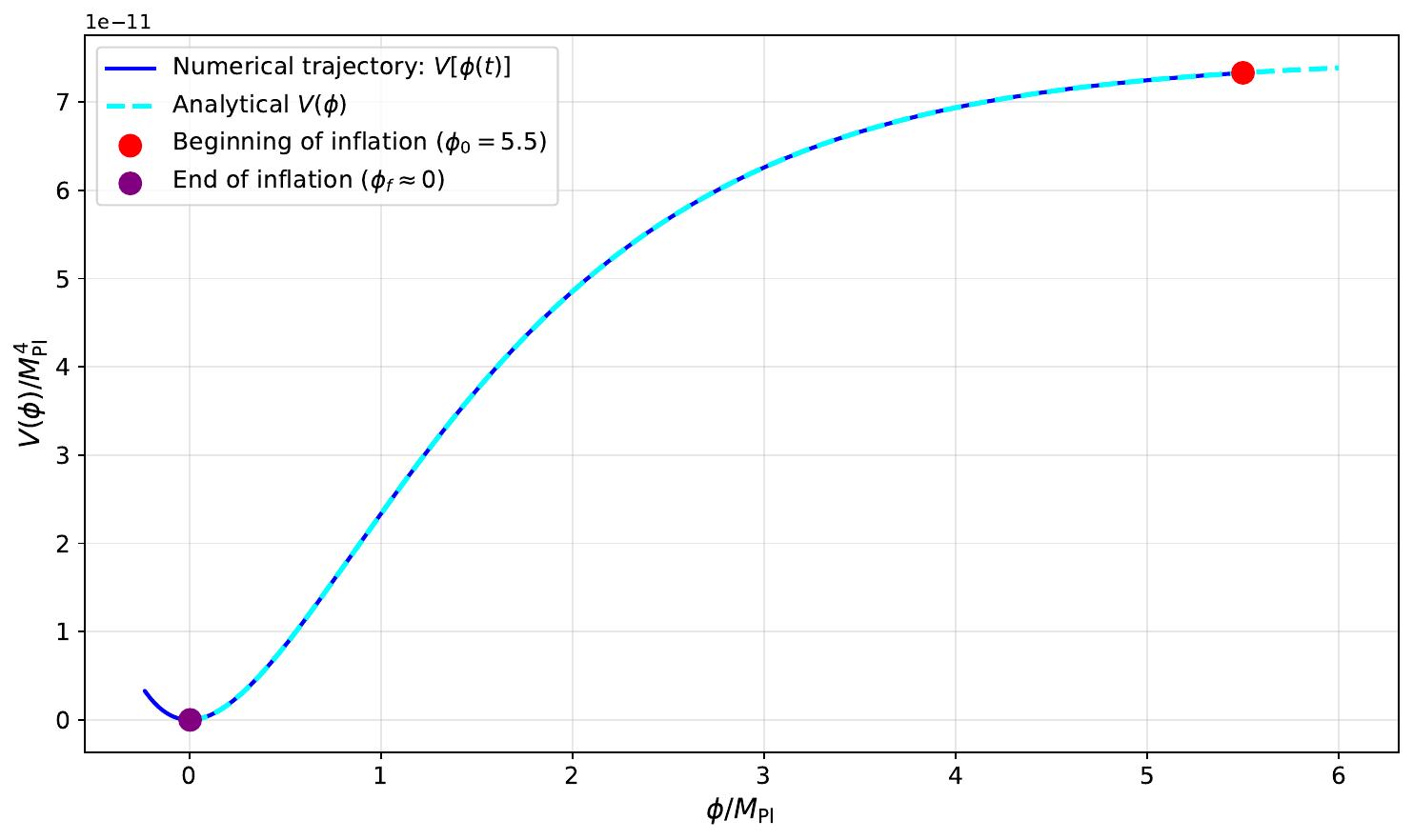}
    \caption{Analytical Starobinsky potential (dashed cyan line) and numerical trajectory of the inflaton field (solid blue line). The field rolls down from the slow-roll plateau to the minimum at $\tilde{\phi} = 0$, where it oscillates after inflation ends.}
    \label{num_sol_Vphi}
\end{figure}

The evolution of the inflaton field along the potential is illustrated in Figure~\ref{num_sol_Vphi}, where the analytical form of the Starobinsky potential is compared with the numerical trajectory obtained from the solution of the coupled Einstein--Klein--Gordon system. The numerical solution accurately follows the analytical potential throughout the entire evolution, confirming the consistency of the integration. The field starts at the plateau region, where the potential is nearly flat, and then gradually rolls down towards the minimum at $\tilde{\phi} = 0$.

\begin{figure}[h!]
    \centering
    \includegraphics[width=8cm]{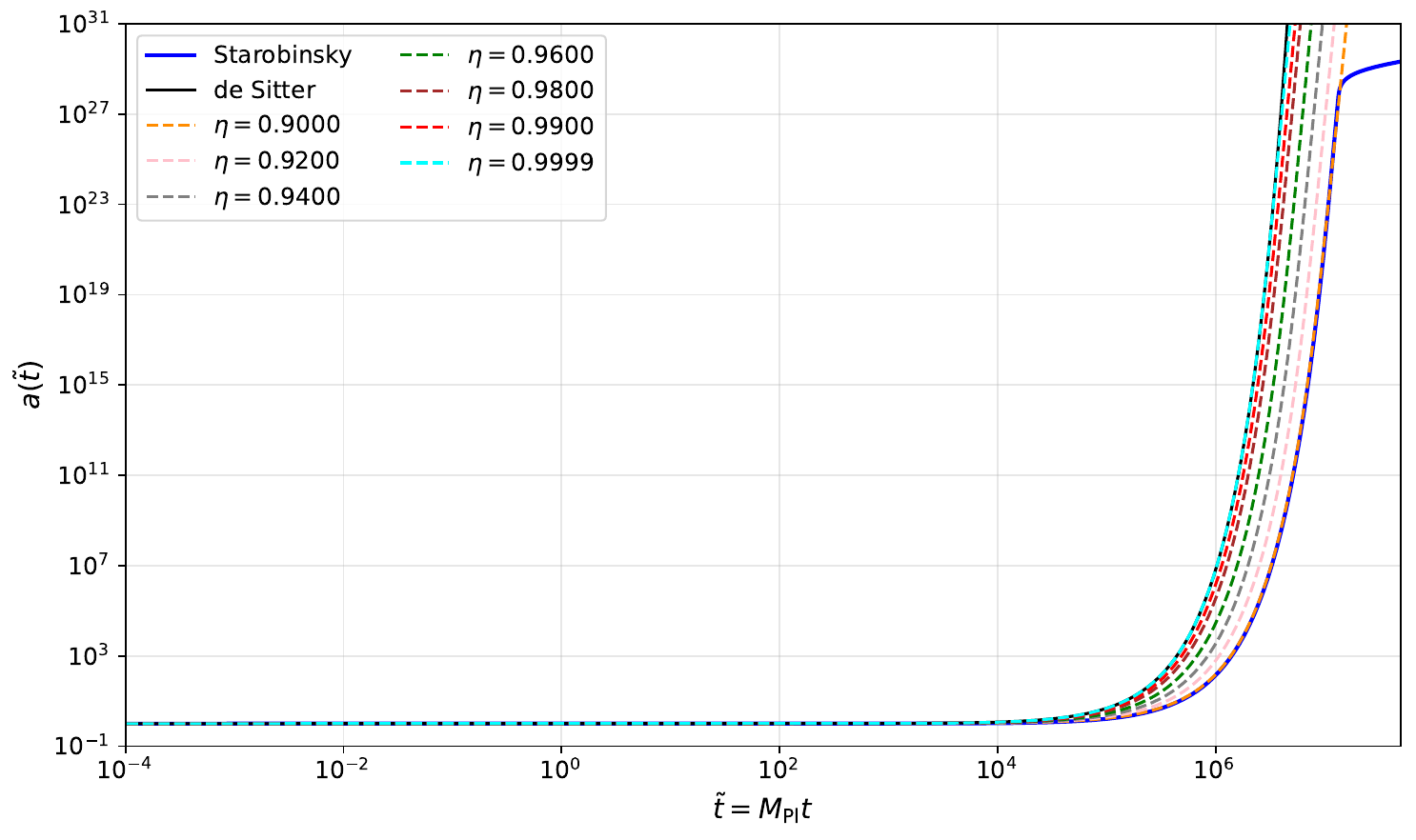}
    \caption{Scale factor evolution in the Starobinsky model (blue solid), compared with de Sitter (black solid) and Mittag--Leffler solutions (colored dashed) for $0.9\leq \eta<1$ and fixed $\tilde{\lambda} = 3.5\times 10^{-5}$. Fractional solutions can recover both behaviors.}
    \label{num_sol_a}
\end{figure}

Figure~\ref{num_sol_a} shows the evolution of the scale factor in the Starobinsky model, together with the pure de Sitter expansion. As expected, the de Sitter curve exhibits a purely exponential growth throughout the entire time interval. In contrast, the Starobinsky solution follows this exponential behavior during the slow-roll phase, but eventually departs from it when the inflaton field reaches the steep region of the potential and begins to oscillate around the minimum, thus marking the end of inflation. This deviation is a clear signature of the graceful exit from the inflationary regime. For the numerical comparison, we fix the de Sitter Hubble scale
$H_{dS}$ and the initial Starobinsky Hubble scale $H_S(0)$ independently, choosing \(H_{dS} > H_S(0)\). Since \(\dot a/a|_{t=0} = H\) for each model, this choice ensures that the two scale factor histories \(a_{dS}(t)\) and \(a_S(t)\) separate already
at intermediate times, rather than remaining nearly coincident throughout the slow-roll phase as they would if \(H_{dS} = H_S(0)\).

We also show the numerical solutions corresponding to the Mittag--Leffler scale factor $a(\tilde{t}) = \sqrt{E_\eta(\tilde{\lambda} \tilde{t}^\eta)}$ for several values of $\eta$ in the range $0.9 \leq \eta < 1$, with $\tilde{\lambda} \equiv \lambda/M_{\rm Pl}^{\eta} = 3.5\times 10^{-5}$. This value of $\tilde{\lambda}$ is chosen such that the fractional solution fits both the Starobinsky (with $\eta = 0.9$) and de Sitter scale factors (with $\eta$ close to unity).

The parameter $\tilde{\lambda}$ sets the time scale that separates the slow-growth regime from the accelerated one. The qualitative behavior is the following: for \(\tilde{t} \ll \tilde{\lambda}^{-1/\eta}\), the argument of the Mittag--Leffler
function satisfies \(z = \tilde{\lambda} \tilde{t}^\eta \ll 1\), and the scale factor remains nearly constant, \(a_\eta(\tilde{t}) \simeq 1 + \tilde{\lambda} \tilde{t}^\eta/(2\Gamma(1+\eta))\). For \(\tilde{t} \gg \tilde{\lambda}^{-1/\eta}\), instead, \(z \gg 1\) and the scale factor enters a regime of rapid growth $a_\eta(\tilde{t}) \simeq \eta^{-1/2}\exp\!\left(\tilde{\lambda}^{1/\eta}\tilde{t}/2\right)$, which follows from the asymptotic form $E_\eta(z)\sim\eta^{-1}\exp(z^{1/\eta})$ for $0<\eta<1$. This behavior admits a physical interpretation in terms of the temporal memory encoded in the fractional derivative. The Caputo derivative is non-local by construction, with a power-law
kernel that weights past configurations. It is therefore natural to
interpret the fractional order \(\eta\) as a memory index,
controlling the effective strength of the influence of past states
on the present dynamics. In this reading, \(\eta \to 1\) corresponds
to the memoryless limit, in which the Mittag--Leffler scale factor
reduces to a pure exponential and the standard de Sitter behaviour
is recovered.

In summary, although the effective equation of state corresponds formally to $\omega = -1$ and the fractional Hubble parameter remains constant, the underlying fractional structure encodes a richer dynamical content. In particular, the nonlocal character of the fractional derivative allows the background evolution to mimic features of a dynamical inflationary phase—such as that arising from the inflaton dynamics in the Starobinsky scenario.

Thus, although the source is effectively a cosmological constant, the fractional framework modifies the way the expansion approaches the de Sitter regime, introducing an initial slow-growth phase controlled by the fractional order. This makes it a useful toy model for exploring how temporal nonlocality affects early-time acceleration. Nevertheless, it should be emphasised that the Mittag--Leffler solutions considered here do not possess an intrinsic mechanism for a graceful exit from inflation. This suggests that, in the present fractional framework, the end of inflation would require an additional physical mechanism—such as a coupling to ordinary matter, a dissipative term, or a transition triggered by the fractional order itself.

\section{Effective de Sitter phase and its physical interpretation}\label{phy_interp}

From Eqs.~\eqref{rho_frac} and~\eqref{p_frac}, we observe that the solution given by the Mittag--Leffler eigenfunction~\eqref{mittag_leffler_sol} leads to
\begin{equation}
    \rho = \frac{3\lambda^2}{32\pi}\, ,
    \qquad
    p = -\frac{3\lambda^2}{32\pi}\, ,
    \label{rho_p_lambda}
\end{equation}
which immediately implies an equation-of-state parameter $\omega \equiv p/\rho = -1$.

Two remarks are in order. First, in order to preserve the physical units of the energy density, $[\rho] = M_{\rm Pl}^4$, we introduce the scaled fractional derivative
\begin{equation}
    d^{\eta} \rightarrow C_{\eta}\, d^{\eta},
    \label{C_d_eta}
\end{equation}
where $[C_{\eta}] = M_{\rm Pl}^{1-\eta}$ is a constant with dimensions of mass to the appropriate power. Recalling that $[\lambda] = M_{\rm Pl}^{\eta}$, and using the reduced Planck mass defined by $(8\pi G)^{-1} = M_{\rm Pl}^{2}$, Eq.~\eqref{rho_frac} leads to the physical form
\begin{equation}
    \frac{8\pi G}{3}\rho = \frac{\rho}{3M_{\rm Pl}^{2}} = \frac{C_{\eta}^2 \lambda^2}{4} = H_{\eta}^2,
    \label{friedmann_frac_units}
\end{equation}
where we have introduced the fractional Hubble parameter
\begin{equation}
    H_{\eta} \equiv \frac{1}{2}\frac{C_{\eta}\, d^{\eta} A(t)}{A(t)}.
    \label{H_frac}
\end{equation}
In the limit $\eta \to 1$, the fractional derivative reduces to the ordinary derivative, and $H_{\eta}$ consistently approaches the standard Hubble parameter $H(t) = \dot a(t)/a(t)$. Moreover, for the Mittag--Leffler solution~\eqref{mittag_leffler_sol}, Eq.~\eqref{H_frac} yields
\begin{equation}
    H_{\eta} = \frac{C_{\eta}\lambda}{2},
    \label{H_eta}
\end{equation}
which is consistent with Eq.~\eqref{friedmann_frac_units}. Together, Eqs.~\eqref{friedmann_frac_units} and~\eqref{H_frac} constitute the fractional Friedmann equation.

Second, a direct connection with the cosmological constant $\Lambda_{\rm dS}$ characterizing the de Sitter solution can be established. In that case, for values of \(\eta \lesssim 1\) where the model approximates
de Sitter inflation, the energy density during inflation is given by
\begin{equation}
    \rho_{\rm dS} = 3 H_{\eta}^2 M_{\rm Pl}^{2} = \Lambda_{\rm dS} M_{\rm Pl}^{2}.
\end{equation}
Comparing with Eq.~\eqref{friedmann_frac_units}, we find
\begin{equation}
    C_{\eta}\lambda = 2\,\sqrt{\frac{\Lambda_{\rm dS}}{3}}\, .
    \label{lambda_Lambda}
\end{equation}
Therefore, the rescaled eigenvalue $C_{\eta}\lambda$ of the Mittag--Leffler scale factor is directly related to the de Sitter cosmological constant $\Lambda_{\rm dS}$.

Additionally, we can translate observational bounds on the inflationary energy scale into constraints on $\lambda$. From the upper bound on the Hubble scale during inflation~\cite{Planck2018Inflation},
\begin{equation}
    H_{*} < 2.5 \times 10^{-5} \, M_{\rm Pl} \quad (95\%\ {\rm CL}),
\end{equation}
and using the relation $\Lambda_{\rm dS} = 3 H_{*}^2$, we obtain
\begin{equation}
    \Lambda_{\rm dS} < 1.88 \times 10^{-9} \, M_{\rm Pl}^2.
\end{equation}
Using Eq.~\eqref{lambda_Lambda}, we then find
\begin{equation}
    M_{\eta}\equiv C_{\eta}\lambda < 5.0 \times 10^{-5} \, M_{\rm Pl}\, ,
\end{equation}
where we have defined the scale of fractional inflation $M_{\eta}$ in a similar way as $M$ is the characteristic scale of inflation for the Starobinsky model (see Section~\ref{num_sec}). In fact, both scales are of the same order of magnitude, and for $\eta \to 1$, $\lambda < 5.0 \times 10^{-5} \, M_{\rm Pl}$, which is consistent with our choice of parameters in the numerical analysis (see Figure~\ref{num_sol_a} and the discussion therein). These estimates show that the fractional framework can accommodate an inflationary background at the appropriate energy scale, with $\lambda$ directly connected to the energy scale of the early Universe.

\section{Final remarks}
\label{final}

In this work we have explored a fractional extension of the gravitational dynamics under the effective vacuum condition $p=-\rho$, in which the nonlocal structure of the fractional derivative operator modifies the accelerated expansion of the early Universe without the need for an auxiliary scalar field. At the background level, the model admits a de Sitter--like solution, with a constant fractional Hubble parameter $H_\eta = C_\eta\lambda/2$, driven by a Mittag--Leffler scale factor $a(t) =\sqrt{E_\eta(\lambda t^\eta)}$. For suitable parameters, this solution follows the growth of the scale factor in the Starobinsky model during inflation, without the need for an inflaton potential or slow-roll
dynamics. However, a complete inflationary scenario must also account for the generation of primordial perturbations and their observable imprints, such as the scalar spectral index $n_s$ and the tensor-to-scalar ratio $r$.
In the standard paradigm, these quantities arise from the quantization of the Mukhanov--Sasaki variable, whose dynamics are governed by the time dependence of the Hubble parameter through the slow-roll parameters.
In our fractional model, the fractional Hubble parameter $H_\eta$ is constant, so that the slow-roll--like parameters built from it vanish identically (see below), and the standard perturbative formalism cannot be directly applied.

\subsubsection{On the role of the slow-roll parameters}

In the present scenario, there is no inflaton slowly rolling down a potential, and therefore the physical interpretation of any proposed slow-roll parameters is different. In the context of fractional cosmology, we must therefore be cautious and regard any definition of such parameters as a diagnostic tool for quantifying deviations from a pure de Sitter inflationary stage.

If we take the standard slow-roll parameters as reference and introduce the fractional slow-roll parameters, defined as
\begin{eqnarray}
    \epsilon^{(1)} \equiv -\frac{\dot{H}}{H^2}\rightarrow \epsilon_{\eta}^{(1)} \equiv -\frac{d^{\eta} H_{\eta}}{H_{\eta}^2}\, ,\\
    \epsilon^{(2)} \equiv \frac{1}{H}\frac{\dot{\epsilon}^{(1)}}{\epsilon^{(1)}}\rightarrow \epsilon_{\eta}^{(2)} \equiv \frac{1}{H_{\eta}}\frac{d^{\eta}\epsilon_{\eta}^{(1)}}{\epsilon_{\eta}^{(1)}}\, ,
\end{eqnarray}
then for the Mittag--Leffler solution we have $H_\eta = \text{const.}$, so that $\epsilon_\eta^{(1)} = 0$. Consequently, $\epsilon_\eta^{(2)}$ becomes indeterminate, since both the numerator and the denominator vanish identically. However, the limit $\epsilon_\eta^{(2)} \to 0$ is recovered for any regular deformation of the background that breaks the exact de Sitter symmetry. In the exact de Sitter case, the standard relations
\begin{equation}
n_s = 1 - 2\epsilon_{\eta}^{(1)} - \epsilon_{\eta}^{(2)}, \qquad r = 16\epsilon_{\eta}^{(1)},
\end{equation}
yield $n_s = 1$ and $r = 0$, up to the indeterminate contribution from $\epsilon_\eta^{(2)}$.

Such a scenario is observationally excluded: current measurements of the scalar spectral index by the \textit{Planck} mission~\cite{Planck2018Inflation}, Atacama Cosmology Telescope~\cite{AtacamaCosmologyTelescope:2025nti}, and the South Pole Telescope~\cite{SPT-3G:2025bzu} show a statistically significant deviation from exact scale invariance and place nontrivial upper bounds on $r$.

It is still possible to construct suitable slow-roll parameters adapted to the fractional structure. Indeed, for $\eta \neq 1$, the scale factor $a_{\eta}(t) = \sqrt{E_\eta(\lambda t^\eta)}$ is not purely exponential (see Eq.~\eqref{mittag_leffler_sol} and Figure~\ref{num_sol_a}), and its effective expansion rate $\dot{a}_{\eta}/a_{\eta}$ acquires a time dependence even though $H_\eta$ remains constant (see Eq.~\eqref{H_eta}). Then, we introduce
\begin{equation}
    \mathcal{H}_{\eta}\equiv \frac{\dot{a}_{\eta}(t)}{a_{\eta}(t)}\NS{\,.}
\end{equation}

In the same spirit as the original slow-roll parameters, which quantify departures from de Sitter inflation and characterise its end, this suggests a natural generalization of the slow-roll parameters, defined as
\begin{equation}
\epsilon_{\mathcal{H}}^{(1)} \equiv -\frac{\dot{\mathcal{H}}_{\eta}}{\mathcal{H}_\eta^2} ,
\qquad
\epsilon_{\mathcal{H}}^{(2)} \equiv \frac{1}{\mathcal{H}_\eta} \frac{\dot{\epsilon}_{\mathcal{H}}^{(1)}}{\epsilon_{\mathcal{H}}^{(1)}}.
\label{slow_roll_frac}
\end{equation}
These quantities vanish in the limit $\eta \to 1$, recovering the exact de Sitter case, while for $\eta \neq 1$ they provide a measure of the departure from exponential expansion induced by the fractional structure.  In this sense, and as mentioned before, we emphasize that our latter definition of the slow-roll parameters should be regarded as a diagnostic tool rather than a mechanism responsible for ending inflation.

\begin{figure}[h!]
    \centering
    \includegraphics[width=8cm]{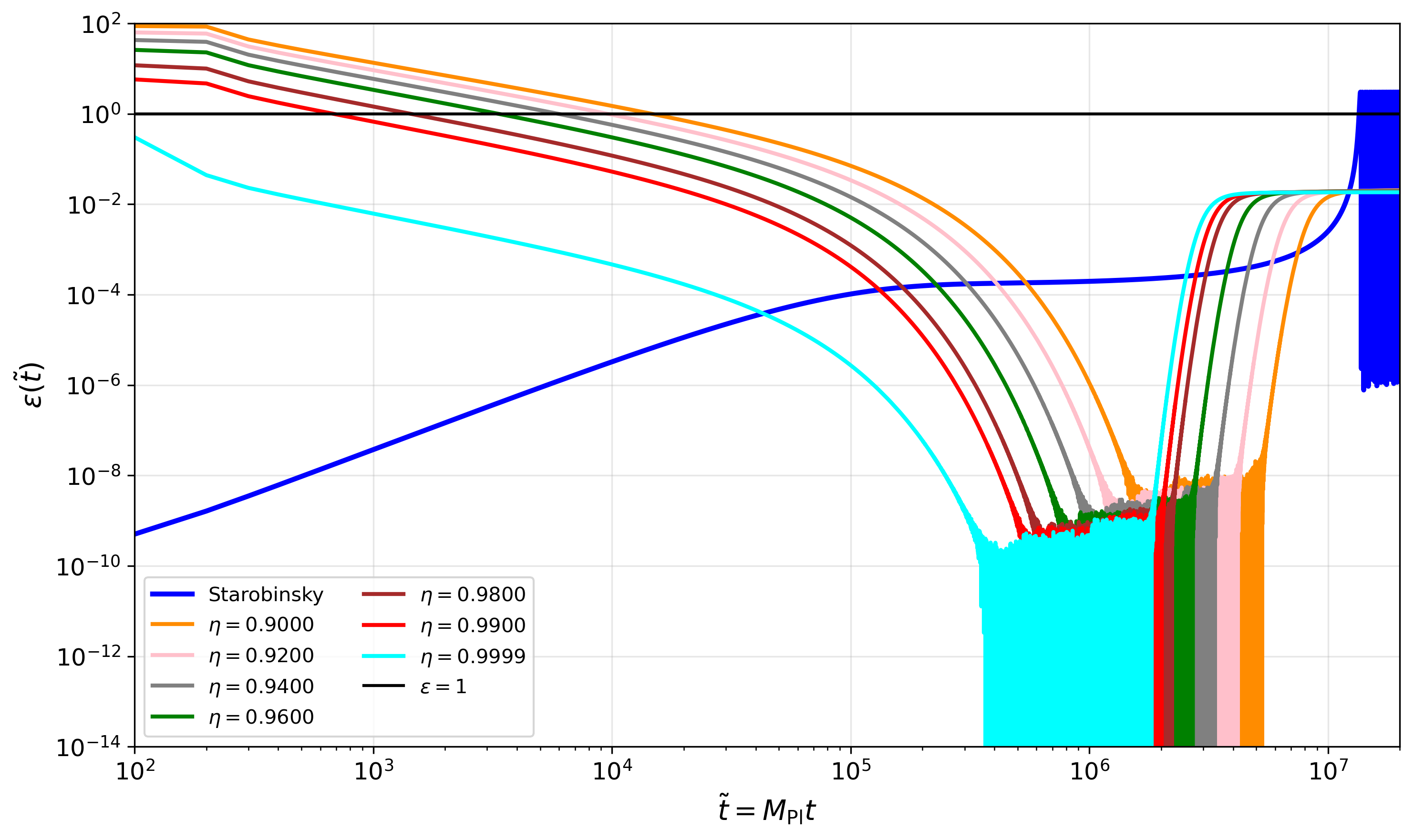}
    \caption{First slow-roll parameter for Starobinsky (solid blue) and fractional Mittag--Leffler solutions (\(\epsilon_{\mathcal{H}}^{(1)}\)). The horizontal line marks \(\epsilon = 1\). Starobinsky crosses it from below at the end of inflation; the fractional case crosses it from above and decays towards zero. See text for more details.}
    \label{num_sol_epsilon}
\end{figure}

Figure~\ref{num_sol_epsilon} shows that \(\epsilon_{\mathcal{H}}^{(1)}\) crosses unity from above at early times and subsequently remains below it. This behaviour is in contrast with the Starobinsky case (blue line), where \(\epsilon\) grows from \(\sim 10^{-10}\) and crosses unity from below. The diagnostic therefore indicates that even a generalized form of exponential expansion leads to never-ending inflation. This observation raises a crucial question: how can a theory characterized by a constant fractional Hubble rate
produce viable primordial spectra?

\subsubsection{Cosmological perturbations}
A promising direction is suggested by the intrinsically non-local structure of the theory, which may fundamentally alter the dynamics of linear perturbations and lead to a departure from the standard Mukhanov--Sasaki picture. In conventional inflation, scalar perturbations in Fourier space satisfy the local second-order equation
\begin{equation}
v_k'' + \left(k^2 - \frac{z''}{z}\right) v_k = 0,
\end{equation}
where primes denote derivatives with respect to conformal time, defined by $d\tau = dt/a(t)$, and $z$ encodes background information through
\begin{equation}
z = a \sqrt{2\epsilon}\, M_{\rm Pl}\, ,
\end{equation}
with $\epsilon = -\dot{H}/H^2$. The near scale invariance of the power spectrum originates from the slow time dependence of $H$, which determines the structure of $z''/z$.

In contrast, when the gravitational sector is constructed using fractional derivatives, the perturbation equations inherit temporal non-locality. The dynamical operator acting on $v_k$ is no longer a standard local second-order differential operator. Instead, memory effects are expected to modify the effective evolution of perturbations, potentially leading to a scale-dependent spectrum even if the background is asymptotically de Sitter.

As a consequence, the primordial power spectrum may acquire corrections that are purely fractional in origin. In particular, one may obtain: a nontrivial spectral tilt without invoking slow-roll dynamics, characteristic distortions in the detailed shape of the spectrum, and potentially distinctive non-Gaussian signatures. If these deviations depend solely on the fractional order of the derivative, they would constitute a genuine observational imprint of the fractional structure of the theory.

In this sense, the scenario clearly warrants further investigation, both at the conceptual and phenomenological levels. Nevertheless, the analysis presented here shows that the fractional field equations admit a consistent accelerated background under the effective vacuum condition $p=-\rho$, without the introduction of an additional scalar degree of freedom. The origin of the vacuum equation of state, as well as a mechanism for ending inflation, remain open questions.

\section*{Acknowledgments}
EC acknowledges financial support from the Generalitat Valenciana through PROMETEO PROJECT CIPROM/2022/13 and from
Ministerio de Ciencia, Innovaci\'on y Universidades and Agencia Estatal de Investigaci\'on (AEI) under Project PID2025-171322NB-C21 (MICIU/AEI/10.13039/501100011033).
E. C. is funded by the Beatriz Galindo contract BG23/00163 (Spain). F.X.L.C. acknowledges the University of Alicante (UA) for the research stay during which part of this work was carried out, as well as the Department of Physics and the Relativistic Astrophysics and Theoretical Physics group of (UA) for their hospitality.
\bibliographystyle{unsrt}
\bibliography{references}
\end{document}